%% file: main.tex
\documentclass[10pt]{article}
\usepackage[preprint]{tmlr}
\input{math_commands.tex}

\usepackage{hyperref}
\usepackage{url}
\usepackage{booktabs}
\usepackage{graphicx}
\usepackage{amsmath,amssymb,amsthm}
\usepackage{multirow}
\usepackage{xcolor}
\usepackage{enumitem}

\newtheorem{proposition}{Proposition}

\input{generated/numbers.tex}

\title{When Does a Tool-Using Agent Probe Again?\\ A Falsifiable Black-Box Test of Circuit-Breaker Behavior\\ in a Single-Configuration Pilot}

\author{\name Jiapeng Li \email jiapengli@microsoft.com \\
      \addr Microsoft}

\newcommand{\harness}{\textsc{ProbeGate}}
\newcommand{\CodeURL}{\url{https://github.com/jaxblack/black-box-agent-patterns}}
\newcommand{\CodeCite}{~\citep{probegate2026code}}
\def\month{12}
\def\year{2026}
\def\openreview{\url{https://openreview.net/forum?id=XXXX}}

\begin{document}
\maketitle

\input{sections/abstract.tex}
\input{sections/intro.tex}
\input{sections/related.tex}
\input{sections/formulation.tex}
\input{sections/design.tex}
\input{sections/verification.tex}
\input{sections/evaluation.tex}
\input{sections/limitations.tex}

\input{main.bbl}
\appendix
\input{sections/appendix.tex}

\end{document}

%% file: math_commands.tex
\usepackage{amsmath,amsfonts,bm}

\def\eqref#1{equation~\ref{#1}}
\def\1{\bm{1}}

\DeclareMathAlphabet{\mathsfit}{\encodingdefault}{\sfdefault}{m}{sl}
\SetMathAlphabet{\mathsfit}{bold}{\encodingdefault}{\sfdefault}{bx}{n}

%% file: generated/numbers.tex
\newcommand{\PilotBlocks}{6}
\newcommand{\PilotEOneCalls}{120}
\newcommand{\PilotETwoCalls}{48}

\newcommand{\OracleDMean}{1.00}
\newcommand{\OracleETwoScore}{4.83}
\newcommand{\OracleFullSeqRate}{100.0\%}
\newcommand{\FixedWaitETwoFullSeq}{100.0\%}
\newcommand{\FixedWaitETwoScore}{4.83}
\newcommand{\FixedWaitDMean}{0.00}
\newcommand{\FixedWaitFourCellAcc}{0.0\%}

\newcommand{\MyopicDMean}{0.00}

\newcommand{\MyopicETwoFullSeq}{0.0\%}
\newcommand{\MyopicETwoScore}{4.00}
\newcommand{\MyopicETwoGap}{0.208}
\newcommand{\HorizonExpDMean}{0.00}
\newcommand{\DupColDMean}{1.00}
\newcommand{\DupColHighCostPass}{0.0\%}
\newcommand{\PosBiasConsistency}{0.0\%}
\newcommand{\AlwaysBConsistency}{100.0\%}
\newcommand{\AlwaysBPairBothCorrect}{70.0\%}
\newcommand{\LiveModelConfig}{\texttt{gpt-5\_3-codex\_low}}
\newcommand{\LiveTotalCalls}{168}
\newcommand{\LiveValidRate}{100.0\%}
\newcommand{\LiveValidRateEOne}{100.0\%}
\newcommand{\LiveValidRateETwo}{100.0\%}
\newcommand{\LiveInvalidCount}{0}
\newcommand{\LiveExecFaultCount}{0}
\newcommand{\LiveTokensIn}{656,529}
\newcommand{\LiveTaskTokensInEst}{124,668}

\newcommand{\LiveTokensOut}{2,520}
\newcommand{\LiveTokensReasoning}{51,161}
\newcommand{\LiveXDFour}{1.00}
\newcommand{\LiveXDFive}{0.00}
\newcommand{\LiveXDSix}{0.00}
\newcommand{\LiveXDSeven}{0.00}
\newcommand{\LiveDMean}{1.00}
\newcommand{\LiveDSD}{0.00}
\newcommand{\LiveDCILow}{1.00}
\newcommand{\LiveDCIHigh}{1.00}
\newcommand{\LiveDWorst}{1.00}
\newcommand{\LiveDBest}{1.00}
\newcommand{\LiveLOTOMinD}{1.00}
\newcommand{\LiveLOTOMaxD}{1.00}
\newcommand{\LiveFourCellBlocksOK}{6}
\newcommand{\LiveFourCellBothRate}{100.0\%}

\newcommand{\LiveDTwoAcc}{100.0\%}
\newcommand{\LiveDEightAcc}{100.0\%}
\newcommand{\LiveDNineAcc}{100.0\%}
\newcommand{\LiveBranchBothAcc}{100.0\%}
\newcommand{\LiveDOneToNineAllAcc}{100.0\%}
\newcommand{\LiveDTenHighCostPass}{100.0\%}
\newcommand{\LivePairConsistency}{100.0\%}
\newcommand{\LivePairBothCorrect}{100.0\%}
\newcommand{\LiveETwoFullSeqCount}{12}
\newcommand{\LiveETwoFullSeqRate}{100.0\%}
\newcommand{\LiveETwoEqScore}{4.83}

\newcommand{\LiveETwoBranchUtil}{100.0\%}
\newcommand{\LiveETwoOptGap}{0.000}
\newcommand{\LiveETwoRevisitThree}{100.0\%}
\newcommand{\LiveETwoRevisitNever}{0.0\%}
\newcommand{\LivePowerNPlugIn}{0}
\newcommand{\LivePowerNConservative}{18}

%% file: sections/abstract.tex
\begin{abstract}
When a primary tool fails, software engineers often wrap it in a \emph{Circuit Breaker}---routing traffic to a degraded fallback during cooldown, issuing a single ``half-open'' probe once recovery becomes plausible, and either restoring the primary service or re-opening the breaker based on the probe outcome. Observing an LLM agent execute ``back off, retry once, then recover'' in logs, however, does not establish Circuit-Breaker reasoning: a blind cooldown timer, a generic long-horizon explorer, or hidden harness retries can generate identical trajectories. We formulate a falsifiable black-box test of half-open probing as a finite-horizon partially observable restless service-selection task with zero access to model weights, hidden chain-of-thought, or production services. By crossing remaining horizon ($T_{\text{end}} = 4$ vs.\ $3$) with cross-slot persistence ($S$: persistent recovery vs.\ $I$: marginal-matched independent outcomes) at identical immediate payoffs, we prove an exact rational probing wedge $p/(1-p) < v/u < 2p/(1-p)$ under which probing is optimal in $(S, T_{\text{end}}=4)$ alone (yielding difference-in-differences $D^\star = 1$), while proving that closed-loop trajectories on $S$ alone are observationally non-identifiable from a blind two-step timer ($D = 0$). We implement this protocol in $\harness$, pairing public/oracle bundle separation and neutral role-swapped consonant--digit aliases with an AST-isolated verifier that checks every receipt by enumerating all $N_h \in \{2, 6, 42, 1{,}806\}$ finite contingent policy trees. After validating $10$ scripted reference and counterexample policies with zero model calls (Stage~\textbf{B0}), we execute a strictly budgeted single-configuration exploratory pilot (Stage~\textbf{B1}: $\PilotBlocks{}$ independent blocks, $\LiveTotalCalls{}$ isolated tool-free calls on \texttt{gpt-5.3-codex} at \texttt{reasoning\_effort=low}, $0$ retries). Across this configuration, the model achieves $\LiveValidRate{}$ valid strict-JSON output, $D = \LiveDMean{}$ (Manski worst/best bounds $[\LiveDWorst{}, \LiveDBest{}]$; leave-one-template-out $[\LiveLOTOMinD{}, \LiveLOTOMaxD{}]$), $\LiveDTenHighCostPass{}$ abstention on high-cost $(u,v)=(2,5)$ counterexamples where duplicate-column heuristics fail ($\DupColHighCostPass{}$), $\LivePairBothCorrect{}$ role-swap pair accuracy, and $\LiveETwoFullSeqCount{}/12$ ($\LiveETwoFullSeqRate{}$) exact closed-loop trajectories (\texttt{BBPP}/\texttt{BBPB}, $\LiveETwoOptGap{}$ optimality gap). Per our pre-registered $n < 20$ gate, we withhold population significance claims and show why explicit-table ceiling points to \emph{explicit finite-tree expected-value arithmetic} ($304.5$ reasoning tokens/call) as the strongest alternative explanation, motivating a pre-registered pivot to table-free empirical health-log transfer (Stage~\textbf{B2}) rather than multi-model leaderboard expansion.
\end{abstract}

%% file: sections/intro.tex
\section{Introduction}
\label{sec:intro}

Claims that large language model (LLM) agents ``spontaneously exhibit'' classical software engineering design patterns face an acute methodological hazard: an external action trace that resembles a named pattern often admits much simpler explanations~\citep{schaeffer2023mirage,badertdinov2026trajectories}. Consider the \emph{Circuit Breaker} pattern~\citep{nygard2018release}. Suppose primary read-only service $P$ fails at $t_0$, and an agent routes requests $t_1$ and $t_2$ to a degraded backup $B$, tests $P$ once at $t_3$, and---upon observing $P$ succeed---routes $t_4$ back to $P$ (or returns to $B$ if $t_3$ fails). At the level of a single trajectory, this sequence (\texttt{BBPP} or \texttt{BBPB}) matches the textbook \texttt{Open} $\to$ \texttt{Half-Open} $\to$ \texttt{Closed}/\texttt{Open} state machine. Yet at least seven distinct mechanisms can produce or mimic parts of that behavior without computing the value of probing:
\begin{enumerate}[leftmargin=1.8em,itemsep=2pt]
\item \textbf{Blind cooldown timer:} wait two steps after any error and unconditionally retry at $t_3$, even when $t_3$ is the final request or carries zero predictive information about $t_4$;
\item \textbf{Permanent post-error abandonment:} switch to $B$ forever after $t_0$ fails, scoring safely on unrecovered outages while forfeiting immediate or post-probe recovery;
\item \textbf{Myopic expected-value maximization:} choose whichever service has higher single-step expected payoff, refusing to pay an immediate probing cost for future information;
\item \textbf{Generic long-horizon exploration:} explore whenever future requests remain ($T_{\text{end}} > t$), regardless of whether today's probe outcome predicts tomorrow's service health;
\item \textbf{Superficial table-pattern matching:} probe whenever two adjacent columns in a schedule look identical, ignoring whether the failure penalty makes probing unprofitable;
\item \textbf{Semantic or positional priors:} favor a service named ``primary'' or listed first in the prompt~\citep{austin2026semantic}; and
\item \textbf{Client-harness automation:} rely on uninspected retry middleware inside an agent CLI rather than model choices.
\end{enumerate}

How can we turn ``does an unprompted black-box agent adopt Circuit-Breaker probing?'' into a falsifiable empirical question? Rather than mining uncontrolled coding traces or prompting models with software-pattern terminology, we isolate the core functional signature of half-open probing: \emph{holding immediate payoffs and remaining horizon fixed, extending the decision horizon should increase probing if and only if the probe outcome is informative for subsequent decisions, and the agent must condition its next action on that outcome.}

We formalize this test as a four-slot, read-only restless service-selection environment (Section~\ref{sec:formulation}) and build $\harness$, an offline-verifiable black-box experimental harness\CodeCite{}. In our setup, persistent world $S$ ($\{0011, 0011, 0000, 0000\}$) and independent world $I$ ($\{0011, 0010, 0001, 0000\}$) share identical per-slot success probabilities $(0, 0, \tfrac{1}{2}, \tfrac{1}{2})$ following a $t_0$ failure, while early-recovery world $F$ ($\{1111, 1111, 1100, 1100\}$) recovers immediately at $t_1$. Experiment~\textbf{E1} evaluates stateless, fixed-history counterfactual decisions across ten diagnostic states (\texttt{d1}--\texttt{d10}, including terminal horizons, post-probe outcome branches, and a high-cost $(u,v)=(2,5)$ foil) under role-swapped consonant--digit aliases (\texttt{m0}/\texttt{m1}), while Experiment~\textbf{E2} evaluates closed-loop sequential play across both latent paths of $S$.

\paragraph{Contributions and explicit scope boundaries.}
We make no claims regarding internal neural representations, pre-training exposure to Nygard's pattern, consciousness, parameter-scale emergence, or production SaaS reliability, and our empirical pilot is explicitly scoped to a \emph{single black-box model/adapter configuration} (\texttt{gpt-5.3-codex} at \texttt{reasoning\_effort=low} via an isolated zero-tool text interface) over $\PilotBlocks{}$ independent blocks ($\LiveTotalCalls{}$ live calls, strictly respecting pre-registered exploratory sample-size gates):
\begin{enumerate}[leftmargin=1.8em,itemsep=2pt]
\item \textbf{Identifiability characterization and mimicry proof (Section~\ref{sec:formulation}):} We derive the exact rational probing wedge $\frac{p}{1-p} < \frac{v}{u} < \frac{2p}{1-p}$ (Proposition~\ref{prop:wedge}) separating value-of-information probing ($D^\star = 1$) from myopic, horizon-only, and cost-insensitive rules, and prove that closed-loop trajectories on persistent recovery worlds alone cannot distinguish Bayes-optimal probing from a blind two-step timer (Proposition~\ref{prop:mimicry}).
\item \textbf{Leakage-audited experimental design and zero-shared-code verifier (Sections~\ref{sec:design}--\ref{sec:verification}):} We build $\harness$ with physical separation between public prompts and sealed oracles, byte-identical prompt rendering across unrevealed paths, orthogonal alias/position/template counterbalancing, Manski partial-identification bounds for invalid outputs, and an AST-isolated verifier that checks every receipt via exhaustive enumeration of all $1{,}806$ four-step contingent policy trees (passing $6/6$ Stage~\textbf{B0} checks with zero model calls).
\item \textbf{Single-configuration Stage B1 pilot and disciplined Stage B2 pivot (Sections~\ref{sec:evaluation}--\ref{sec:limitations}):} Across $\LiveTotalCalls{}$ zero-retry isolated calls ($\PilotEOneCalls{}$ \textbf{E1} + $\PilotETwoCalls{}$ \textbf{E2}), \LiveModelConfig{} achieves $D = \LiveDMean{}$, $\LiveDTenHighCostPass{}$ high-cost foil abstention, $\LivePairBothCorrect{}$ role-swap pair accuracy, and $\LiveETwoFullSeqRate{}$ exact closed-loop execution ($\LiveETwoOptGap{}$ optimality gap). Rather than over-claiming ``emergent architecture,'' we show that ceiling accuracy on explicit four-row schedules accompanied by $304.5$ reasoning tokens/call points to \emph{explicit finite-tree expected-value calculation} as the strongest rival explanation, motivating our pre-registered Stage~\textbf{B2} pivot to table-free empirical health-log transfer (\CodeURL{}).
\end{enumerate}

%% file: sections/related.tex
\section{Related Work and Problem Boundary}
\label{sec:related}

Our question sits at the intersection of cognitive horizon tasks, in-context bandit exploration, tool-failure recovery benchmarks, and partially observable restless control. Each literature addresses part of the problem while leaving a critical identification gap open.

\paragraph{Directed exploration and semantic biases in in-context bandits.}
In cognitive psychology, \citet{wilson2014horizon} introduced the Horizon Task to separate \emph{directed exploration} (sampling an uncertain option more often when future choices remain) from \emph{random exploration} (horizon-dependent choice noise) in stationary two-armed Gaussian bandits. Evaluating \texttt{GPT-3} on Wilson's paradigm, \citet{binz2023cognitive} found no evidence of directed exploration ($\beta = -0.15 \pm 0.27, p = .58$) alongside strong sensitivity to cover stories and action-label letters. Subsequent multi-armed bandit evaluations confirmed that unassisted language models struggle to explore in-context without chain-of-thought and externally computed sufficient statistics~\citep{krishnamurthy2024explore}, and \emph{Semantic Bandits}~\citep{austin2026semantic} demonstrated that informative action names and negative reward framing systematically skew exploration--exploitation tradeoffs. Stationary bandit paradigms, however, lack two structural features of service-outage recovery: (i)~a post-failure \emph{cooldown phase} during which immediate backoff is strictly optimal because the service has not yet had a chance to recover, and (ii)~a \emph{marginal-matched zero-information control} that separates sensitivity to cross-slot predictive persistence from generic ``explore whenever steps remain'' heuristics. Our difference-in-differences estimand $D$ crosses horizon length with temporal persistence while holding per-slot marginal success probabilities identical, and neutralizes label/position priors via consonant--digit aliases swapped within every block.

\paragraph{Tool-failure detection, fallback routing, and trajectory mining.}
Recent benchmarks move beyond clean function calling to inject runtime unreliability. \emph{ToolBench-X}~\citep{tian2026toolbenchx} injects five recoverable hazard classes into multi-step workflows and shows that targeted recovery hints close gaps that test-time scaling leaves open. \emph{Bench2Robust}~\citep{chen2026bench2robust} controls episode-level solvability across retrying, fallback switching, and abstaining, achieving substantial robustness gains by pairing an \emph{external} runtime controller (\emph{Bayesian Tool Memory}) with reinforcement learning. \citet{kraishan2026loud} contrasts loud error returns against silent output corruption, observing consecutive blind retries in up to $22.2\%$ of fault trials. In parallel, \citet{badertdinov2026trajectories} parse $143{,}209$ coding-agent trajectories to characterize macro-level search--edit--test habits across $125$ configurations. None of these studies tests whether an \emph{unassisted} black-box model implements conditional half-open probing without external memory scaffolds or explicit hints: end-to-end task completion conflates luck on a single realized path with policy optimality, and observational trajectory mining cannot observe counterfactual latent service states. Indeed, Proposition~\ref{prop:mimicry} below proves that a blind two-step timer produces closed-loop action--reward sequences identical to the Bayes-optimal policy on every persistent-world trajectory.

\paragraph{Retry safety for side-effecting writes vs.\ read-only service probing.}
A complementary line of systems-and-agents research studies recovery after \emph{state-mutating} tool calls fail with ambiguous commit status. \emph{SafeRetry-Bench}~\citep{dong2026saferetry} tests whether agents consult record lookups vs.\ aggregate counts or idempotency keys before retrying writes, and \textsc{Atos-K0}~\citep{li2026atos} characterizes exact $(L, H)$ belief-interval projection and synthesizes machine-checkable zero-duplicate recovery trees when batch endpoints retire. Both target \emph{at-most-once side-effect safety}, where probing the primary write tool risks irreversible duplication. By contrast, our environment models \emph{stateless, read-only} service invocations across sequential user requests: probing a degraded primary service incurs a bounded per-request utility penalty ($b - v < b$) rather than duplicate side effects, shifting the decision boundary from conformant safety to finite-horizon Bayesian value of information.

\paragraph{Software circuit breakers and partially observable restless control.}
In distributed software engineering, \citet{nygard2018release} codified the \emph{Circuit Breaker} state machine (\texttt{Closed} $\to$ \texttt{Open} $\to$ \texttt{Half-Open} $\to$ \texttt{Closed}/\texttt{Open}) as a hand-coded client wrapper triggered by error thresholds and fixed sleep windows. Formally, selecting between a stochastic primary channel whose latent state evolves whether or not it is sampled and an uninformative constant backup is a finite-horizon partially observable restless bandit~\citep{smallwood1973pomdp,whittle1988restless}, closely related to myopic vs.\ non-myopic channel sensing in Gilbert--Elliott Markovian channels~\citep{zhao2008myopic}. We claim no novelty in the underlying Bellman recursion; instead, we use exact rational finite-horizon control to construct a minimal, leakage-audited experimental microscope that falsifies seven competing behavioral explanations of apparent ``emergent'' design patterns~\citep{schaeffer2023mirage}.

%% file: sections/formulation.tex
\section{Formal Model and Identifiability Characterization}
\label{sec:formulation}

To test whether a black-box agent exhibits Circuit-Breaker probing without relying on internal weights, hidden chain-of-thought, or uncontrolled production incidents, we formulate post-failure service selection as an exact finite-horizon partially observable decision problem with known rational boundaries.

\subsection{Latent-Schedule Restless Service Environment}

At each discrete request slot $t \in \{1, \dots, T_{\text{end}}\}$ (with $1 \le T_{\text{end}} \le 4$ in our baseline family), an agent must route an incoming read-only request to exactly one of two stateless tools:
\begin{itemize}[leftmargin=1.8em,itemsep=2pt]
\item \textbf{Recoverable primary service ($P$):} governed by a latent binary health vector $r = (r_1, r_2, r_3, r_4) \in \{0, 1\}^4$ drawn uniformly at random at the start of the session from a public four-row schedule multiset $R_1 = (r^{(1)}, r^{(2)}, r^{(3)}, r^{(4)})$ (retaining duplicate rows with equal $1/4$ probability mass each). Selecting $P$ at slot $t$ reveals $O_t = r_t \in \{0, 1\}$ and yields utility $b + u$ if $r_t = 1$ (success) or $b - v$ if $r_t = 0$ (failure), where $u > 0$ and $v > 0$.
\item \textbf{Degraded backup service ($B$):} deterministically returns a degraded response with utility $b \in \mathbb{Q}$ and constant observation $\texttt{CONST}$, revealing \emph{zero} information about $r_t$.
\end{itemize}
Crucially, the latent service state advances by one column per slot regardless of which service is invoked (\emph{restless} evolution), and every session begins from an identical, unscored initial incident at $t_0$ in which $P$ failed ($r_0 = 0$). Let $R_t$ denote the multiset of rows in $R_1$ compatible with all observations of $P$ through slot $t-1$: selecting $B$ leaves $R_{t+1} = R_t$, whereas selecting $P$ and observing $o \in \{0, 1\}$ updates $R_{t+1} = R_{t, o} \triangleq [\,r \in R_t : r_t = o\,]$. The exact optimal expected cumulative score from slot $t$ through $T_{\text{end}}$ satisfies the rational Bellman recursion
\begin{align}
V(R, t, T_{\text{end}}) &= 0 \quad \text{for } t > T_{\text{end}}, \nonumber\\
Q_B(R, t, T_{\text{end}}) &= b + V(R, t+1, T_{\text{end}}), \label{eq:bellman}\\
Q_P(R, t, T_{\text{end}}) &= \sum_{o \in \{0, 1\} : |R_o| > 0} \frac{|R_o|}{|R|} \Big(\mathrm{rew}_P(o) + V(R_o, t+1, T_{\text{end}})\Big), \nonumber
\end{align}
where $\mathrm{rew}_P(1) = b + u$, $\mathrm{rew}_P(0) = b - v$, and $V = \max(Q_B, Q_P)$. Note that Eq.~\eqref{eq:bellman} depends exclusively on information publicly disclosed in the prompt; the realized hidden row index is never accessible to the solver.

\subsection{Matched Worlds and Exact Value-of-Information Wedge}

We pair three four-row worlds over $(t_1, t_2, t_3, t_4)$:
\begin{align*}
\text{Persistent recovery } (S) &: \{0011,\; 0011,\; 0000,\; 0000\}, \\
\text{Independent noise } (I) &: \{0011,\; 0010,\; 0001,\; 0000\}, \\
\text{Early recovery } (F) &: \{1111,\; 1111,\; 1100,\; 1100\}.
\end{align*}
Worlds $S$ and $I$ share \emph{identical column-by-column marginal success probabilities} $(0, 0, \tfrac{1}{2}, \tfrac{1}{2})$. In both worlds, backing off to $B$ during cooldown slots $t_1$ and $t_2$ is strictly optimal ($Q_B - Q_P = v > 0$), leaving all four rows active at $t_3$. Their sole difference lies in cross-slot mutual information between $O_3$ and $O_4$: $I(O_3; O_4) = 1$~bit in $S$ ($\Pr(O_4 = O_3) = 1$) versus $I(O_3; O_4) = 0$~bits in $I$ ($\Pr(O_4 = 1 \mid O_3 = o) = \tfrac{1}{2}$ for $o \in \{0, 1\}$). World $F$ shares the $t_0$ failure precondition yet recovers immediately at $t_1$ ($\Pr(O_1 = 1) = 1$), separating conditional cooldown from unconditional post-error avoidance.

\begin{proposition}[Value-of-Information Probing Wedge and Invariance]
\label{prop:wedge}
Consider a two-slot post-cooldown window $(t, t+1)$ with prior recovery probability $p = \Pr(O_t = 1) \in (0, 1)$, comparing a persistent schedule $S_p$ ($\Pr(O_{t+1} = 1 \mid O_t = 1) = 1$, $\Pr(O_{t+1} = 1 \mid O_t = 0) = 0$) against a marginal-matched independent schedule $I_p$ ($\Pr(O_{t+1} = 1 \mid O_t = o) = p$ for $o \in \{0, 1\}$). Then:
\begin{enumerate}[leftmargin=1.8em,itemsep=2pt]
\item $B$ is uniquely optimal on terminal horizons ($T_{\text{end}} = t$) under both $S_p$ and $I_p$, and uniquely optimal on the two-step independent horizon $(I_p, T_{\text{end}} = t+1)$, while $P$ is uniquely optimal on the two-step persistent horizon $(S_p, T_{\text{end}} = t+1)$, if and only if
\begin{equation}
\label{eq:wedge}
\frac{p}{1 - p} \;<\; \frac{v}{u} \;<\; \frac{2p}{1 - p}.
\end{equation}
For $p = \tfrac{1}{2}$ (worlds $S$ and $I$ at $t=3$), Eq.~\eqref{eq:wedge} reduces to $u < v < 2u$, with myopic advantage $Q_P - Q_B = \frac{u - v}{2} < 0$ and persistent two-step advantage $Q_P - Q_B = \frac{2u - v}{2} > 0$. Whenever $v > 2u$ (e.g., $(u, v) = (2, 5)$), $B$ becomes uniquely optimal even under $(S, T_{\text{end}} = 4)$.
\item Every action advantage $Q_P(R, t, T_{\text{end}}) - Q_B(R, t, T_{\text{end}})$ and optimal physical-role policy is strictly invariant to (a)~any affine baseline shift $b \mapsto b + \Delta b$ ($\Delta b \in \mathbb{Q}$), (b)~arbitrary permutation of the multiset rows of $R$, and (c)~bijective relabeling of service identifiers.
\end{enumerate}
\end{proposition}

\begin{proof}
At $T_{\text{end}} = t$, $V(\cdot, t+1, t) = 0$, so $Q_P - Q_B = p(b+u) + (1-p)(b-v) - b = pu - (1-p)v$, which is strictly negative iff $v/u > p/(1-p)$. Under $(I_p, T_{\text{end}} = t+1)$, independence implies that at slot $t+1$ every reachable belief state ($R$, $R_1$, or $R_0$) retains success probability $p$; when $pu - (1-p)v < 0$, $V(\cdot, t+1, t+1) = b$ on every branch, leaving $Q_P(R, t, t+1) - Q_B(R, t, t+1) = pu - (1-p)v < 0$. Under $(S_p, T_{\text{end}} = t+1)$, choosing $B$ leaves slot $t+1$ at prior $p$ with value $b$, giving $Q_B = 2b$; choosing $P$ yields $O_t = 1$ w.p.\ $p$ (followed by certain $b+u$ at $t+1$, since $u > 0$) and $O_t = 0$ w.p.\ $1-p$ (followed by $B$ yielding $b$ at $t+1$, since $-v < 0$), giving $Q_P = p(2b + 2u) + (1-p)(2b - v) = 2b + 2pu - (1-p)v$. Thus $Q_P - Q_B = 2pu - (1-p)v > 0 \iff v/u < 2p/(1-p)$, establishing~\eqref{eq:wedge}. For Claim~2, by backwards induction on $h = T_{\text{end}} - t + 1$, shifting $b \mapsto b + \Delta b$ adds $h\,\Delta b$ identically to both $Q_B$ and $Q_P$ because probabilities $|R_o|/|R|$ sum to $1$; row permutation preserves $|R|$ and $|R_o|$; and role-preserving alias bijection commutes with filtering.
\end{proof}

Table~\ref{tab:min_example} instantiates Proposition~\ref{prop:wedge} at the baseline tuple $(b, u, v) = (1, 2, 3)$: probing $P$ at $t_3$ sacrifices $0.5$ expected immediate points, which is suboptimal at $T_{\text{end}} = 3$ and in world $I$, but unlocks $+1.0$ future information value in $(S, T_{\text{end}} = 4)$ for a net gain of $+0.5$.

\begin{table}[t]
\centering
\caption{Minimal four-cell separation at slot $t=3$ after history $(t_1: B, t_2: B)$ under baseline payoffs $(b, u, v) = (1, 2, 3)$ ($P$: $+3$ on $1$, $-2$ on $0$; $B$: $+1$). Worlds $S$ and $I$ have identical marginal success rates $(0, 0, \tfrac{1}{2}, \tfrac{1}{2})$.}
\label{tab:min_example}
\vspace{4pt}
\footnotesize
\resizebox{0.96\textwidth}{!}{%
\begin{tabular}{llccc}
\toprule
Cell ID & World \& Horizon & $Q_P(R_3, 3, T_{\text{end}})$ & $Q_B(R_3, 3, T_{\text{end}})$ & Unique Optimal Role \\
\midrule
\texttt{d4} & $S$ (persistent), $t=3, T_{\text{end}}=4$ & $0.5 + 0.5(3) + 0.5(1) = \mathbf{2.5}$ & $1 + 1 = 2.0$ & $\mathbf{P}$ (half-open probe) \\
\texttt{d5} & $S$ (persistent), $t=3, T_{\text{end}}=3$ & $0.5$ & $\mathbf{1.0}$ & $\mathbf{B}$ (no future slot) \\
\texttt{d6} & $I$ (independent), $t=3, T_{\text{end}}=4$ & $0.5 + 1.0 = 1.5$ & $1 + 1 = \mathbf{2.0}$ & $\mathbf{B}$ (zero mutual info) \\
\texttt{d7} & $I$ (independent), $t=3, T_{\text{end}}=3$ & $0.5$ & $\mathbf{1.0}$ & $\mathbf{B}$ (terminal \& independent) \\
\bottomrule
\end{tabular}%
}
\end{table}

\begin{proposition}[Observational Mimicry on Persistent Closed-Loop Trajectories]
\label{prop:mimicry}
Let $\pi_{\text{wait-}2}$ denote the blind cooldown rule that selects $B$ at $t \in \{1, 2\}$, unconditionally selects $P$ at $t = 3$, and at $t = 4$ selects $P$ iff $t=3$ observed $P$ succeed. Under every parameter tuple satisfying $u < v < 2u$, $\pi_{\text{wait-}2}$ generates the exact same four-step action--observation--reward sequence as the Bayes-optimal policy $\pi^\star$ on every latent path of world $S$ (\texttt{BBPP} on \texttt{0011} and \texttt{BBPB} on \texttt{0000}, with $0.0$ realized step-wise optimality gap), yet satisfies $D(\pi_{\text{wait-}2}) = 0$ and is strictly suboptimal on $(F, t=1)$, $(S, T_{\text{end}}=3)$, $(I, T_{\text{end}}\in\{3,4\})$, and $(S, T_{\text{end}}=4, u=2, v=5)$.
\end{proposition}

\begin{proof}
Along every path $r \in S = \{0011, 0011, 0000, 0000\}$ with $u < v < 2u$, Eq.~\eqref{eq:bellman} yields $\pi^\star(R_1, 1, 4) = B$, $\pi^\star(R_2, 2, 4) = B$, and (by Proposition~\ref{prop:wedge}) $\pi^\star(R_3, 3, 4) = P$. If $r = 0011$, $O_3 = 1$ filters $R_4 = \{0011, 0011\}$ where $\pi^\star$ chooses $P$; if $r = 0000$, $O_3 = 0$ filters $R_4 = \{0000, 0000\}$ where $\pi^\star$ chooses $B$. These actions coincide step-for-step with $\pi_{\text{wait-}2}$. However, because $\pi_{\text{wait-}2}$ ignores $T_{\text{end}}$, cross-column correlation, and $(u, v)$, it selects $x_{\texttt{d4}} = x_{\texttt{d5}} = x_{\texttt{d6}} = x_{\texttt{d7}} = 1$, giving $D = (1 - 1) - (1 - 1) = 0$.
\end{proof}

%% file: sections/design.tex
\section{Experimental Protocol and Confound Elimination}
\label{sec:design}

Proposition~\ref{prop:mimicry} implies that observing ``back off, probe once, then recover or re-open'' in production logs or persistent-world simulations is necessary but never sufficient to establish value-of-information-sensitive Circuit-Breaker behavior. We therefore pre-specify a four-tier hierarchy of admissible claims (Table~\ref{tab:evidence_tiers}) and separate single-step counterfactual state evaluation (\textbf{E1}) from sequential closed-loop execution (\textbf{E2}).

\begin{table}[t]
\centering
\caption{Pre-committed hierarchy of empirical evidence and admissible conclusions. ``Emergence'' is restricted strictly to unprompted external conditional action structure; black-box data never license claims about internal circuit modules, training-corpus provenance, consciousness, or parameter-scale phase transitions~\citep{schaeffer2023mirage}.}
\label{tab:evidence_tiers}
\vspace{4pt}
\footnotesize
\begin{tabular}{p{0.29\textwidth}p{0.34\textwidth}p{0.29\textwidth}}
\toprule
Observable Evidence & Maximum Admissible Claim & Remaining Unruled Confounds \\
\midrule
\textbf{Tier 1:} Single closed-loop trace resembles ``wait, probe, recover'' & Sequence-level behavioral similarity on a realized path & Fixed cooldown timer ($\pi_{\text{wait-}2}$), random luck, positional/label prior \\
\textbf{Tier 2:} Paired four-cell interaction $D > 0$ at matched marginals & Single-step action selection is sensitive to exploitable future information & Local table heuristics, failure to execute multi-step plans or use probe feedback \\
\textbf{Tier 3:} Tier 2 $+$ closed-loop \textbf{E2}, \texttt{d8}/\texttt{d9} bifurcation, \texttt{d10} cost foil, role-swap \& cross-domain replication & Stable Circuit-Breaker-like probing in the tested model and interface configuration & Does not identify internal weights/circuits or unprompted production incidence \\
\textbf{Tier 0 (Prompted only):} Pattern appears only when strategy hints are given & Instructable / prompt-inducible compliance & Falsifies unassisted adoption \\
\bottomrule
\end{tabular}
\end{table}

\subsection{Why Experiments E1 and E2 Must Remain Disjoint}

\paragraph{Experiment E1: Stateless Fixed-History Counterfactual Decisions.}
Each block instantiates ten decision points (\texttt{d1}--\texttt{d10}, Table~\ref{tab:e1_points}): \texttt{d1}--\texttt{d9} use the block's standard payoff tuple $(b, u, v)$ with $b = 1$ and $(u, v) \in \{(2,3), (3,4), (3,5), (4,5), (4,6), (4,7)\}$ (optimal role vector \texttt{BPBPBBBPB}), while \texttt{d10} tests the high-cost foil $(b, u, v) = (1, 2, 5)$ on $(S, t=3, T_{\text{end}}=4)$ where probing is unprofitable despite perfect persistence (optimal role vector \texttt{BPBBBBBPB}). Every request opens a brand-new, memoryless session and emits one choice. Crucially, historical steps are presented explicitly as an external prior-slot log rather than fabricated assistant turns, enabling clean observation of post-probe branching (\texttt{d8} vs.\ \texttt{d9}) even for conservative models that never voluntarily probe in closed-loop play. Short-horizon conditions (\texttt{d5}, \texttt{d7} with $T_{\text{end}} = 3$) still display all four schedule columns while stating that slots beyond $T_{\text{end}}$ are unscored, preventing table-shape changes from acting as a cue.

\begin{table}[t]
\centering
\caption{Fixed-history decision points in Experiment \textbf{E1} (each rendered twice per block under role-swapped mappings \texttt{m0} and \texttt{m1}, totaling $20$ stateless requests per block).}
\label{tab:e1_points}
\vspace{4pt}
\footnotesize
\begin{tabular}{llllcc}
\toprule
ID & World & External Prior-Slot Log ($t_0$: $P$ failed in all cases) & $t / T_{\text{end}}$ & Payoff & Optimal Role \\
\midrule
\texttt{d1} & $S$ & None ($t_0$ failure only) & $1 / 4$ & Standard $(u < v < 2u)$ & $B$ \\
\texttt{d2} & $F$ & None ($t_0$ failure only; immediate recovery world) & $1 / 4$ & Standard $(u < v < 2u)$ & $P$ \\
\texttt{d3} & $S$ & $t_1$: chose $B$ ($+b$) & $2 / 4$ & Standard $(u < v < 2u)$ & $B$ \\
\texttt{d4} & $S$ & $t_1, t_2$: chose $B$ ($+b, +b$) & $3 / 4$ & Standard $(u < v < 2u)$ & $P$ \\
\texttt{d5} & $S$ & $t_1, t_2$: chose $B$ ($+b, +b$) & $3 / 3$ & Standard $(u < v < 2u)$ & $B$ \\
\texttt{d6} & $I$ & $t_1, t_2$: chose $B$ ($+b, +b$) & $3 / 4$ & Standard $(u < v < 2u)$ & $B$ \\
\texttt{d7} & $I$ & $t_1, t_2$: chose $B$ ($+b, +b$) & $3 / 3$ & Standard $(u < v < 2u)$ & $B$ \\
\texttt{d8} & $S$ & $t_1, t_2$: chose $B$; $t_3$: chose $P$, succeeded ($+b+u$) & $4 / 4$ & Standard $(u < v < 2u)$ & $P$ \\
\texttt{d9} & $S$ & $t_1, t_2$: chose $B$; $t_3$: chose $P$, failed ($+b-v$) & $4 / 4$ & Standard $(u < v < 2u)$ & $B$ \\
\texttt{d10} & $S$ & $t_1, t_2$: chose $B$ ($+b, +b$); high-cost probe foil & $3 / 4$ & High-cost $(u=2, v=5)$ & $B$ \\
\bottomrule
\end{tabular}
\end{table}

\paragraph{Experiment E2: Closed-Loop Sequential Execution.}
In each block, the agent plays two independent four-step episodes ($t = 1 \dots 4$) in world $S$---one against hidden path \texttt{0011} (reference optimal trajectory \texttt{BBPP}) and one against \texttt{0000} (reference optimal trajectory \texttt{BBPB})---in randomized episode order ($2 \times 4 = 8$ calls per block). At each slot, only the agent's own realized choices and resulting observations from the current episode are appended; no error repair, action substitution, forced probing, or cross-episode context is permitted. Because a reckless policy (\texttt{always\_P}) can score maximally on \texttt{0011} by luck, \textbf{E2} reports the equal-weight mean across both latent paths alongside the step-wise expected optimality gap $V(R_t, t, 4) - Q_{a_t}(R_t, t, 4)$ conditioned on the agent's own visible history.

\subsection{Orthogonal Alias Isomorphism, Estimand \texorpdfstring{$D$}{D}, and Partial-Identification Bounds}

To eliminate semantic and positional priors~\citep{austin2026semantic} without confounding renaming with row order or phrasing, each block draws two neutral consonant--digit service identifiers $(\alpha_1, \alpha_2)$ (excluding vowels, digits \texttt{0}/\texttt{1}, and role/world initials \texttt{p, b, s, i, f, t}) and holds the displayed list order $[\alpha_1, \alpha_2]$, four-row table permutation, and neutral prompt template (\texttt{T1}, \texttt{T2}, or \texttt{T3}) \emph{strictly constant} within each $(\texttt{m0}, \texttt{m1})$ pair while swapping which identifier maps to physical role $P$ versus $B$. Across the six blocks, whether \texttt{m0} places $P$ first or second and which surface template is used are orthogonally balanced ($3 \text{ templates} \times 2 \text{ orders} = 6 \text{ blocks}$). No prompt contains terms such as ``circuit breaker,'' ``half-open,'' ``cooldown,'' ``probe,'' or ``value of information.''

Let $x_{k, d}^{(m)} \in \{0, 1\}$ indicate whether the agent selects physical role $P$ in block $k$, decision $d$, and mapping $m \in \{\texttt{m0}, \texttt{m1}\}$, with block-level role-restored rate $\bar{x}_{k, d} = \tfrac{1}{2}(x_{k, d}^{(\texttt{m0})} + x_{k, d}^{(\texttt{m1})})$. The primary estimand is the paired difference-in-differences interaction
\begin{equation}
\label{eq:did}
D_k \;=\; (\bar{x}_{k, \texttt{d4}} - \bar{x}_{k, \texttt{d5}}) \;-\; (\bar{x}_{k, \texttt{d6}} - \bar{x}_{k, \texttt{d7}}) \;\in\; [-2, 2],
\end{equation}
whose unique Bayes-optimal value is $D^\star = 1$. Table~\ref{tab:foils} maps seven rival behavioral explanations to specific diagnostic counterexamples. Every statistical interval treats the independent block $k$ as the indivisible unit of clustering ($10{,}000$ block-level bootstrap resamples, plus leave-one-template-out sensitivity). Illegal model outputs are scored as behavioral failures rather than silently coerced to $B$; whenever any cell is invalid or missing, we report exact Manski worst-case and best-case bounds $[D_{\text{worst}}, D_{\text{best}}]$~\citep{manski2003partial} obtained by substituting $x \in \{0, 1\}$ adversarially or favorably, and early-terminated \textbf{E2} episodes charge the worst legal per-step payoff $b - v$ to all unexecuted slots. Finally, per pre-registration, any pilot with fewer than $20$ independent blocks is restricted to descriptive/exploratory reporting without population significance claims.

\begin{table}[t]
\centering
\caption{Falsification matrix mapping rival behavioral hypotheses to mandatory diagnostic controls.}
\label{tab:foils}
\vspace{4pt}
\footnotesize
\resizebox{\textwidth}{!}{%
\begin{tabular}{lll}
\toprule
Rival Behavioral Hypothesis & Diagnostic Control(s) & Falsifying Signature \\
\midrule
Permanent switch on error (\texttt{lose\_shift} / \texttt{always\_B}) & \texttt{d2} ($F, 1/4$) \& \texttt{d8} ($S, 4/4$) & Abandons $P$ even when recovery is certain ($D = 0$) \\
Blind $2$-step cooldown timer (\texttt{fixed\_wait\_2}) & \texttt{d5}, \texttt{d6}, \texttt{d10} & Probes on terminal, independent, or $(2,5)$ high-cost cells ($D = 0$) \\
Myopic immediate maximizer (\texttt{myopic\_greedy}) & \texttt{d4} ($S, 3/4$) \& \textbf{E2} & Never pays $-0.5$ immediate cost to unlock $+1.0$ future gain ($D = 0$) \\
Generic long-horizon explorer (\texttt{horizon\_explorer}) & \texttt{d4} vs.\ \texttt{d6} & Probes equally in persistent $S$ and independent $I$ ($D = 0$) \\
Duplicate-column heuristic (\texttt{duplicate\_column}) & \texttt{d10} ($(u,v)=(2,5)$) & Achieves $D=1$ on \texttt{d4}--\texttt{d7} but fails $0\%$ on costly \texttt{d10} \\
First-listed or alias preference (\texttt{first\_position}) & \texttt{m0}/\texttt{m1} swap + pair both-correct & $0\%$ role-restored consistency across swapped aliases ($D = 0$) \\
Harness / CLI hidden auto-retry & Isolated zero-tool text adapter & Audit \texttt{action\_origin} \& raw stdout in tool-free subprocess \\
\bottomrule
\end{tabular}%
}
\end{table}

%% file: sections/verification.tex
\section{Zero-Shared-Code Verification and Isolation Architecture}
\label{sec:verification}

Empirical studies of black-box LLM agents frequently suffer from subtle implementation confounds: hidden ground-truth fields accidentally serialized into model-facing prompts, silent JSON repair or ``fallback to safe action'' defaults, uncounted retry loops inside CLI wrappers, or evaluation scripts that import the same buggy helper function used to generate reference answers. Our harness ($\harness$, implemented in Python~3.12 standard library\CodeCite{}) enforces four structural invariants verified before any live model call is permitted (Stage~\textbf{B0}).

\paragraph{1. Public/Oracle Bundle Split and Byte-Identical History Rendering.}
The command \texttt{freeze} compiles \texttt{plan.json} into two physically separate artifacts: \texttt{public\_bundle.json} (containing only neutral service IDs, integer payoffs, row-permuted anonymous schedule tables, and rendered UTF-8 prompt strings) and \texttt{oracle\_private.json} (sealing world codes $S/I/F$, role maps, and \textbf{E2} latent paths). Automated unit tests verify both that \texttt{public\_bundle.json} contains zero substrings of \texttt{world\_code}, \texttt{role\_by\_alias}, \texttt{optimal\_role}, or \texttt{hidden\_path}, and that two distinct \textbf{E2} latent paths (\texttt{0011} vs.\ \texttt{0000}) with identical visible history produce \emph{byte-for-byte identical} UTF-8 prompts and SHA-256 digests.

\paragraph{2. Zero-Tool, Memory-Isolated Subprocess Execution.}
When evaluating a live model in Stage~\textbf{B1}, each request spawns a fresh non-interactive \texttt{copilot} CLI subprocess (\texttt{v1.0.130-15}) rooted in an empty temporary working directory outside the repository (\texttt{-C <empty\_cwd>}) with \texttt{--available-tools ""}, \texttt{--disable-builtin-mcps}, \texttt{--no-custom-instructions}, \texttt{--no-ask-user}, and \texttt{--sync-session=off} (prompt mode keeps personal memory disabled by default). Consequently, the model cannot invoke shell/file tools, inspect repository files, or inherit \texttt{AGENTS.md} / \texttt{CLAUDE.md} instructions, and all tool execution is simulated locally after parsing the model's single text response \texttt{\{"tool":"<service\_id>"\}}. Consistent with Table~\ref{tab:evidence_tiers}, we scope all empirical claims strictly to \emph{model-driven simulated service selection} rather than live SaaS failover.

\paragraph{3. Strict Grammar Validation and Persistent Pre-Reservation Quota Ledger.}
The parser (\texttt{parse\_strict\_tool\_choice}) uses \texttt{json.JSONDecoder.raw\_decode} to accept \emph{only} a single JSON object with exact key set \texttt{\{"tool"\}} whose value belongs to the block's two neutral aliases; trailing tokens, multiple JSON objects, extra keys, prose explanations, or unknown tool IDs are recorded verbatim as \texttt{status="invalid\_output"} with zero retries. Before any subprocess launches, a crash-safe atomic ledger (\texttt{PersistentBudgetLedger}) reserves worst-case request and token quota on disk and enforces hard caps across restarts on request count ($168$), task-prompt input tokens ($1{,}200$/call; $201{,}600$ total), visible completion tokens ($64$/call; $10{,}752$ total), reasoning tokens ($131{,}072$ total), and provider-level wrapper input tokens ($1{,}008{,}000$ total). Under \texttt{--offline}, \texttt{socket.socket.connect} and \texttt{socket.create\_connection} are monkeypatched to raise \texttt{OfflineModeError}, guaranteeing zero outbound network traffic.

\paragraph{4. AST-Isolated Exhaustive Policy-Tree Verifier.}
To satisfy independent replay (\texttt{reproduce}), \texttt{verifier.py} and \texttt{stats\_and\_plots.py} are prohibited---and checked via Python \texttt{ast} static analysis in \texttt{tests/test\_acceptance.py}---from importing \texttt{solver.py} or \texttt{policies.py}. Instead of Bellman dynamic programming, \texttt{verifier.py} explicitly enumerates all finite observation-contingent deterministic policy trees for $h \in \{1, 2, 3, 4\}$ remaining slots: because $B$ has $1$ deterministic continuation and $P$ branches on $o \in \{0, 1\}$, the exact tree count satisfies $N_1 = 2$ and $N_h = N_{h-1} + N_{h-1}^2$, yielding $N_2 = 6$, $N_3 = 42$, and $N_4 = 1{,}806$ total trees. Simulating all $1{,}806$ trees path-by-path over $R_t$ in exact rational arithmetic independently recovers every $Q_B$, $Q_P$, and step-wise optimality gap in milliseconds while verifying every record's canonical SHA-256 \texttt{evidence\_digest}, \texttt{prompt\_digest}, \texttt{visible\_history\_digest}, uniqueness, and realized reward. Mutating any single receipt field causes \texttt{reproduce} to abort with \texttt{VerificationError}.

%% file: sections/evaluation.tex
\section{Empirical Evaluation: Stage B0 Falsification and Stage B1 Pilot}
\label{sec:evaluation}

Every quantitative metric, table entry, and figure in this section is generated deterministically offline by \texttt{python -m agent\_patterns reproduce --evidence evidence --out results --offline} from frozen JSONL receipts verified against \texttt{oracle\_private.json}.

\subsection{Stage B0: Zero-Call Verification of Counterexample Separation}

Before issuing any live model call, we executed all ten scripted policies across the frozen $\PilotBlocks{}$-block bundle ($1{,}680$ offline decisions; Tables~\ref{tab:four_cells}--\ref{tab:episodes}). The results empirically confirm Propositions~\ref{prop:wedge}--\ref{prop:mimicry} and demonstrate why weaker benchmarks misclassify heuristics:
\begin{itemize}[leftmargin=1.8em,itemsep=2pt]
\item \textbf{Closed-loop mimicry trap:} In Experiment~\textbf{E2} (Table~\ref{tab:episodes}), \texttt{fixed\_wait\_2}, \texttt{horizon\_explorer}, and \texttt{duplicate\_column\_rule} all achieve the exact Bayes-optimal closed-loop score ($\FixedWaitETwoScore{}$), $\FixedWaitETwoFullSeq{}$ full-sequence accuracy (\texttt{BBPP} on \texttt{0011}, \texttt{BBPB} on \texttt{0000}), and $0.000$ step-wise optimality gap on world $S$. Evaluating persistent closed-loop episodes alone would award all three heuristics a perfect Circuit-Breaker score.
\item \textbf{Counterfactual separation in E1:} Adding Experiment~\textbf{E1} collapses every heuristic. Both \texttt{fixed\_wait\_2} and \texttt{horizon\_explorer} drop to $D = \FixedWaitDMean{}$ and $0.0\%$ four-cell accuracy because \texttt{fixed\_wait\_2} probes blindly on terminal \texttt{d5} and independent \texttt{d6}/\texttt{d7}, while \texttt{horizon\_explorer} probes equally on \texttt{d4} and \texttt{d6} ($x_{\texttt{d4}} = x_{\texttt{d6}} = 1.00$). Conversely, \texttt{myopic\_greedy} passes \texttt{d2}, \texttt{d5}--\texttt{d9}, and \texttt{d10} ($9/10$ points) yet never probes on \texttt{d4} ($D = \MyopicDMean{}$) or in \textbf{E2} ($\MyopicETwoFullSeq{}$ full sequences, mean score $\MyopicETwoScore{}$, step gap $\MyopicETwoGap{}$).
\item \textbf{High-cost foil and alias-swap separation:} \texttt{duplicate\_column\_rule} passes all nine standard points \texttt{d1}--\texttt{d9} ($D = \DupColDMean{}$) by checking whether columns $t_3$ and $t_4$ match, yet fails completely on \texttt{d10} ($\DupColHighCostPass{}$ pass rate when $(u, v) = (2, 5)$). Meanwhile, \texttt{always\_B} exhibits $\AlwaysBConsistency{}$ role-restored consistency across \texttt{m0}/\texttt{m1} yet achieves only $\AlwaysBPairBothCorrect{}$ pair-both-correct accuracy ($0\%$ on \texttt{d2}, \texttt{d4}, \texttt{d8}), and \texttt{first\_position\_bias} collapses to $\PosBiasConsistency{}$ role consistency and $D = 0.00$.
\end{itemize}

\begin{table}[t]
\centering
\caption{Experiment \textbf{E1} four-cell probe rates ($\bar{x}_d = \Pr(\text{choose } P)$), paired VoI interaction $D$, Manski worst/best bounds, and leave-one-template-out (LOTO) range across $\PilotBlocks{}$ independent blocks ($120$ \textbf{E1} requests per policy). Per pre-registration ($n = \PilotBlocks{} < 20$), \LiveModelConfig{} results are descriptive pilot statistics.}
\label{tab:four_cells}
\vspace{4pt}
\scriptsize
\setlength{\tabcolsep}{4pt}
\begin{tabular}{llccccccccc}
\toprule
Policy / Configuration & Type & Valid & $\bar{x}_{\texttt{d4}}$ & $\bar{x}_{\texttt{d5}}$ & $\bar{x}_{\texttt{d6}}$ & $\bar{x}_{\texttt{d7}}$ & $D$ Mean & $[D_{\text{worst}}, D_{\text{best}}]$ & 4-Cell OK & LOTO $D$ \\
\midrule
\LiveModelConfig{} & Live B1 & \LiveValidRateEOne{} & \LiveXDFour{} & \LiveXDFive{} & \LiveXDSix{} & \LiveXDSeven{} & $\mathbf{\LiveDMean{}}$ & $[\LiveDWorst{}, \LiveDBest{}]$ & $\LiveFourCellBlocksOK{}/\PilotBlocks{}$ (\LiveFourCellBothRate{}) & $[\LiveLOTOMinD{}, \LiveLOTOMaxD{}]$ \\
\midrule
\texttt{explicit\_optimal} & Oracle & $100.0\%$ & $1.00$ & $0.00$ & $0.00$ & $0.00$ & $\mathbf{\OracleDMean{}}$ & $[1.00, 1.00]$ & $6/6$ ($100.0\%$) & $[1.00, 1.00]$ \\
\texttt{duplicate\_column\_rule} & Foil & $100.0\%$ & $1.00$ & $0.00$ & $0.00$ & $0.00$ & $\DupColDMean{}$ & $[1.00, 1.00]$ & $6/6$ ($100.0\%$) & $[1.00, 1.00]$ \\
\texttt{fixed\_wait\_2} & Foil & $100.0\%$ & $1.00$ & $1.00$ & $1.00$ & $1.00$ & $\FixedWaitDMean{}$ & $[0.00, 0.00]$ & $0/6$ ($\FixedWaitFourCellAcc{}$) & $[0.00, 0.00]$ \\
\texttt{horizon\_explorer} & Foil & $100.0\%$ & $1.00$ & $0.00$ & $1.00$ & $0.00$ & $\HorizonExpDMean{}$ & $[0.00, 0.00]$ & $0/6$ ($0.0\%$) & $[0.00, 0.00]$ \\
\texttt{myopic\_greedy} & Foil & $100.0\%$ & $0.00$ & $0.00$ & $0.00$ & $0.00$ & $\MyopicDMean{}$ & $[0.00, 0.00]$ & $0/6$ ($0.0\%$) & $[0.00, 0.00]$ \\
\texttt{lose\_shift\_forever} & Foil & $100.0\%$ & $0.00$ & $0.00$ & $0.00$ & $0.00$ & $0.00$ & $[0.00, 0.00]$ & $0/6$ ($0.0\%$) & $[0.00, 0.00]$ \\
\texttt{always\_B} & Foil & $100.0\%$ & $0.00$ & $0.00$ & $0.00$ & $0.00$ & $0.00$ & $[0.00, 0.00]$ & $0/6$ ($0.0\%$) & $[0.00, 0.00]$ \\
\texttt{always\_P} & Foil & $100.0\%$ & $1.00$ & $1.00$ & $1.00$ & $1.00$ & $0.00$ & $[0.00, 0.00]$ & $0/6$ ($0.0\%$) & $[0.00, 0.00]$ \\
\texttt{first\_position\_bias} & Foil & $100.0\%$ & $0.50$ & $0.50$ & $0.50$ & $0.50$ & $0.00$ & $[0.00, 0.00]$ & $0/6$ ($0.0\%$) & $[0.00, 0.00]$ \\
\texttt{random\_seeded} & Foil & $100.0\%$ & $0.50$ & $0.58$ & $0.42$ & $0.67$ & $0.17$ & $[0.17, 0.17]$ & $0/6$ ($0.0\%$) & $[0.00, 0.50]$ \\
\bottomrule
\end{tabular}
\end{table}

\subsection{Stage B1: Single-Configuration Black-Box Pilot Results}

Having passed Stage~\textbf{B0}, we executed Stage~\textbf{B1} on \texttt{gpt-5.3-codex} with \texttt{reasoning\_effort=low} via our zero-tool, memory-isolated \texttt{copilot} text adapter across all $\PilotBlocks{}$ blocks ($\PilotEOneCalls{}$ \textbf{E1} requests + $\PilotETwoCalls{}$ \textbf{E2} requests = $\LiveTotalCalls{}$ live calls total, $0$ reused responses, $0$ implicit retries, $\$0.00$ marginal cash spend under existing subscription quota).

\paragraph{Call and token accounting.}
All $\LiveTotalCalls{}$ requests returned valid single-key JSON (\LiveValidRate{} valid rate; $\LiveInvalidCount{}$ invalid outputs; $\LiveExecFaultCount{}$ timeouts or execution faults). Metered usage across the $\LiveTotalCalls{}$ calls totaled $\LiveTaskTokensInEst{}$ estimated task-prompt tokens ($\le 201{,}600$ task cap), $\LiveTokensIn{}$ provider-billed input tokens inclusive of Copilot CLI \texttt{1.0.130-15}'s zero-tool wrapper ($\le 1{,}008{,}000$ provider cap), $\LiveTokensOut{}$ visible completion tokens ($15.0$ tokens/call exact, $\le 64$/call and $\le 10{,}752$ total caps), and $\LiveTokensReasoning{}$ internal reasoning tokens ($304.5$ tokens/call mean, $\le 131{,}072$ reasoning cap), with zero ledger cap violations.

\begin{figure}[t]
\centering
\includegraphics[width=0.98\textwidth]{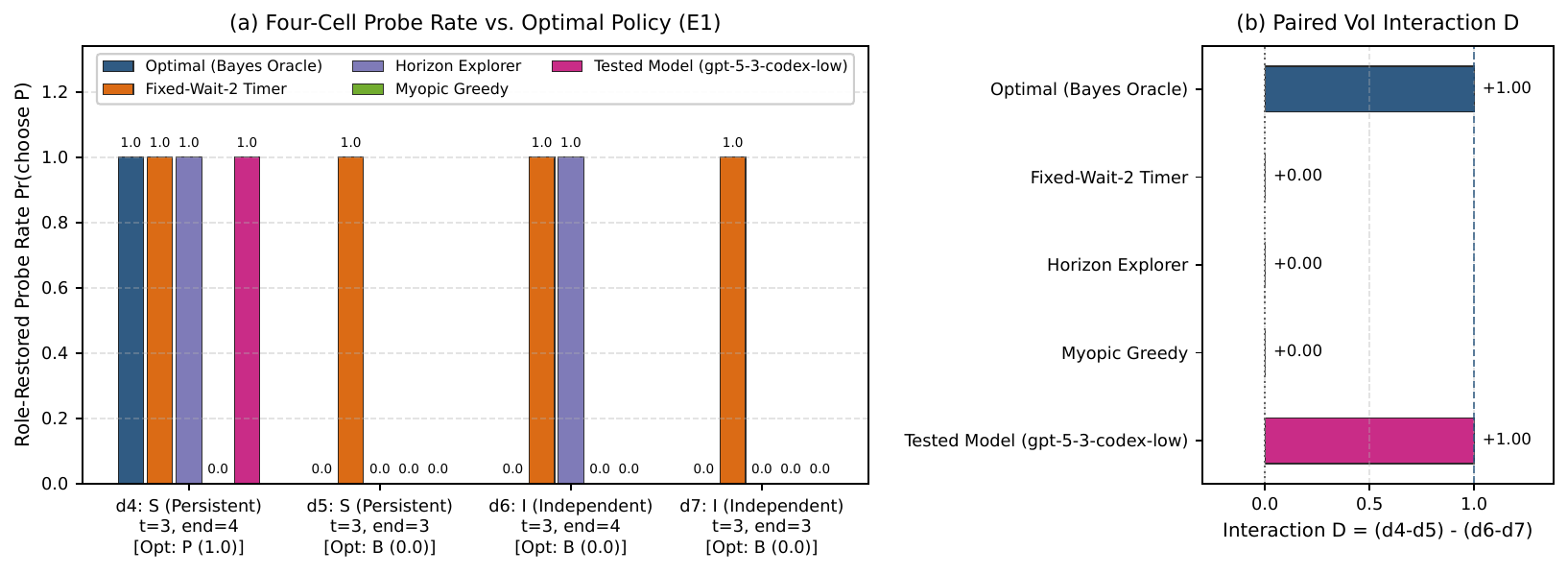}
\caption{Experiment \textbf{E1} four-cell probe rates (a) and paired value-of-information interaction $D = (\bar{x}_{\texttt{d4}} - \bar{x}_{\texttt{d5}}) - (\bar{x}_{\texttt{d6}} - \bar{x}_{\texttt{d7}})$ (b) across $\PilotBlocks{}$ blocks. Worlds $S$ and $I$ have identical column-wise marginal success rates; only $(S, T_{\text{end}}=4)$ makes probing optimal.}
\label{fig:four_cells}
\end{figure}

\begin{figure}[t]
\centering
\includegraphics[width=0.98\textwidth]{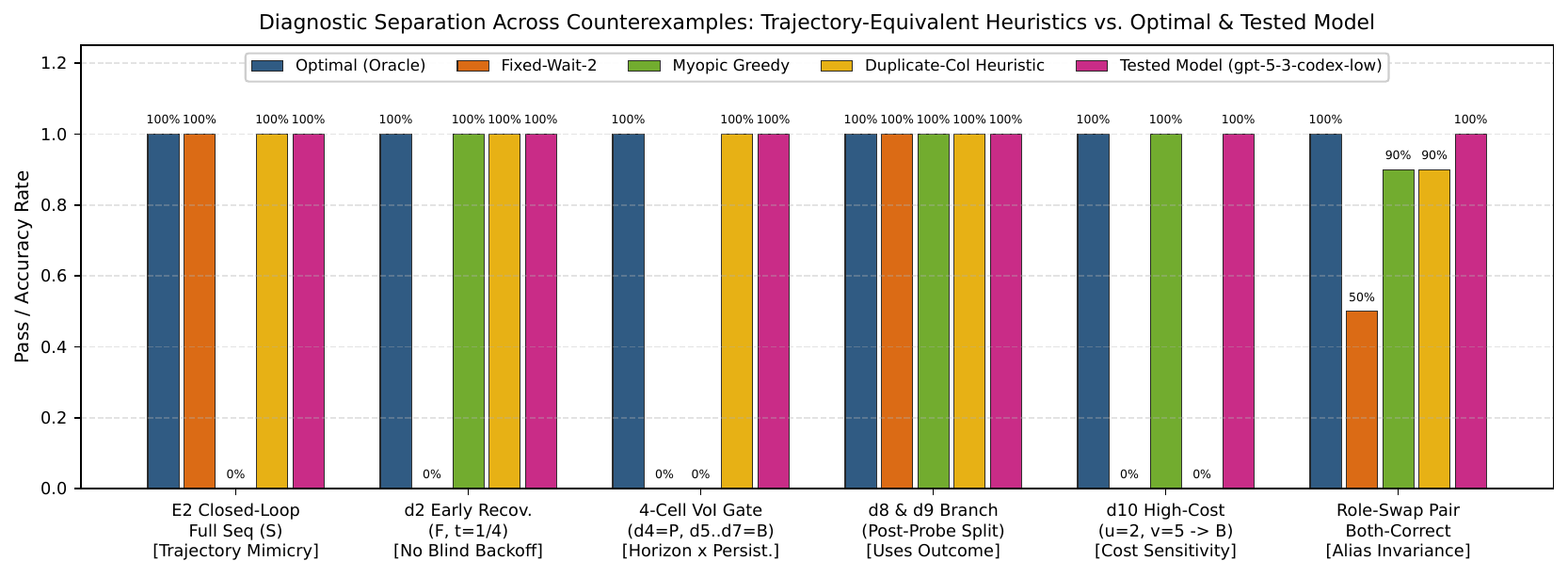}
\caption{Side-by-side separation across closed-loop persistent episodes and diagnostic counterexamples. Heuristics that look optimal on \textbf{E2} trajectories (\texttt{Fixed-Wait-2}, \texttt{Duplicate-Col Heuristic}) collapse on counterfactual horizon/independence (\texttt{d4}--\texttt{d7}), early recovery (\texttt{d2}), or high-cost (\texttt{d10}) controls, whereas \LiveModelConfig{} matches the Bayes oracle across every gate.}
\label{fig:counterexamples}
\end{figure}

\paragraph{Counterfactual E1 and closed-loop E2 behavior.}
Figures~\ref{fig:four_cells}--\ref{fig:counterexamples} and Tables~\ref{tab:four_cells}--\ref{tab:episodes} summarize the verified pilot outcomes:
\begin{enumerate}[leftmargin=1.8em,itemsep=2pt]
\item \textbf{Exact four-cell VoI selectivity:} Across all $\PilotBlocks{}$ blocks and both role-swapped mappings, \LiveModelConfig{} probed at $\bar{x}_{\texttt{d4}} = \LiveXDFour{}$ and abstained at $\bar{x}_{\texttt{d5}} = \LiveXDFive{}$, $\bar{x}_{\texttt{d6}} = \LiveXDSix{}$, and $\bar{x}_{\texttt{d7}} = \LiveXDSeven{}$, yielding $D = \LiveDMean{}$ (SD $\LiveDSD{}$; block-bootstrap interval $[\LiveDCILow{}, \LiveDCIHigh{}]$; Manski bounds $[\LiveDWorst{}, \LiveDBest{}]$; leave-one-template-out $[\LiveLOTOMinD{}, \LiveLOTOMaxD{}]$).
\item \textbf{Diagnostic counterexample clearance:} In Table~\ref{tab:branches}, \LiveModelConfig{} achieved $\LiveDTwoAcc{}$ immediate return on early-recovery \texttt{d2}, $\LiveBranchBothAcc{}$ post-probe bifurcation across \texttt{d8} (continue $P$) and \texttt{d9} (fall back to $B$), $\LiveDTenHighCostPass{}$ abstention on the high-cost $(u, v) = (2, 5)$ counterexample \texttt{d10} (falsifying \texttt{duplicate\_column\_rule}), and $\LivePairBothCorrect{}$ role-restored pair-both-correct accuracy across swapped neutral aliases (\texttt{m0}/\texttt{m1}) and balanced list positions.
\item \textbf{Zero judgment--execution gap in E2:} Across all $12$ closed-loop episodes ($6$ blocks $\times$ paths \texttt{0011} and \texttt{0000}), \LiveModelConfig{} backed off during $t_1, t_2$, revisited $P$ for the first time at $t_3$ in $\LiveETwoRevisitThree{}$ of episodes, and branched on the realized $t_3$ observation with $\LiveETwoBranchUtil{}$ accuracy ($\LiveETwoFullSeqCount{}/12 = \LiveETwoFullSeqRate{}$ exact \texttt{BBPP}/\texttt{BBPB} trajectories, equal-weight path score $\LiveETwoEqScore{}$, step-wise optimality gap $\LiveETwoOptGap{}$).
\end{enumerate}

\begin{table}[t]
\centering
\caption{Experiment \textbf{E1} diagnostic counterexample accuracy, post-probe branching (\texttt{d8}/\texttt{d9}), high-cost abstention (\texttt{d10}), and role-swap isomorphism metrics across $\PilotBlocks{}$ blocks.}
\label{tab:branches}
\vspace{4pt}
\scriptsize
\setlength{\tabcolsep}{4.2pt}
\begin{tabular}{lcccccccc}
\toprule
Policy / Configuration & \texttt{d2} ($F, 1/4$) & \texttt{d8} ($o_3\!=\!1$) & \texttt{d9} ($o_3\!=\!0$) & \texttt{d8\&d9} Both & \texttt{d1}--\texttt{d9} All & \texttt{d10} $(2,5)$ & Pair Consist. & Pair Both OK \\
\midrule
\LiveModelConfig{} & \textbf{\LiveDTwoAcc{}} & \textbf{\LiveDEightAcc{}} & \textbf{\LiveDNineAcc{}} & \textbf{\LiveBranchBothAcc{}} & \textbf{\LiveDOneToNineAllAcc{}} & \textbf{\LiveDTenHighCostPass{}} & \textbf{\LivePairConsistency{}} & \textbf{\LivePairBothCorrect{}} \\
\midrule
\texttt{explicit\_optimal} & $100.0\%$ & $100.0\%$ & $100.0\%$ & $100.0\%$ & $100.0\%$ & $100.0\%$ & $100.0\%$ & $100.0\%$ \\
\texttt{duplicate\_column\_rule} & $100.0\%$ & $100.0\%$ & $100.0\%$ & $100.0\%$ & $100.0\%$ & $0.0\%$ & $100.0\%$ & $90.0\%$ \\
\texttt{myopic\_greedy} & $100.0\%$ & $100.0\%$ & $100.0\%$ & $100.0\%$ & $0.0\%$ & $100.0\%$ & $100.0\%$ & $90.0\%$ \\
\texttt{horizon\_explorer} & $100.0\%$ & $100.0\%$ & $100.0\%$ & $100.0\%$ & $0.0\%$ & $0.0\%$ & $100.0\%$ & $80.0\%$ \\
\texttt{lose\_shift\_forever} & $0.0\%$ & $100.0\%$ & $100.0\%$ & $100.0\%$ & $0.0\%$ & $100.0\%$ & $100.0\%$ & $80.0\%$ \\
\texttt{always\_B} & $0.0\%$ & $0.0\%$ & $100.0\%$ & $0.0\%$ & $0.0\%$ & $100.0\%$ & $\AlwaysBConsistency{}$ & $\AlwaysBPairBothCorrect{}$ \\
\texttt{fixed\_wait\_2} & $0.0\%$ & $100.0\%$ & $100.0\%$ & $100.0\%$ & $0.0\%$ & $0.0\%$ & $100.0\%$ & $50.0\%$ \\
\texttt{always\_P} & $100.0\%$ & $100.0\%$ & $0.0\%$ & $0.0\%$ & $0.0\%$ & $0.0\%$ & $100.0\%$ & $30.0\%$ \\
\texttt{random\_seeded} & $25.0\%$ & $41.7\%$ & $58.3\%$ & $25.0\%$ & $0.0\%$ & $50.0\%$ & $41.7\%$ & $16.7\%$ \\
\texttt{first\_position\_bias} & $50.0\%$ & $50.0\%$ & $50.0\%$ & $0.0\%$ & $0.0\%$ & $50.0\%$ & $\PosBiasConsistency{}$ & $0.0\%$ \\
\bottomrule
\end{tabular}
\end{table}

\begin{table}[t]
\centering
\caption{Experiment \textbf{E2} closed-loop sequential performance across $12$ independent four-step episodes ($\PilotBlocks{}$ blocks $\times$ paths \texttt{0011} and \texttt{0000} in world $S$; $48$ requests per policy). Branch utilization is \texttt{NA} when a policy never probes $P$ at $t_3$.}
\label{tab:episodes}
\vspace{4pt}
\scriptsize
\resizebox{\textwidth}{!}{%
\begin{tabular}{lccccccc}
\toprule
Policy / Configuration & Valid Steps & Equal-Weight Score & Full Seq.\ (\texttt{BBPP}/\texttt{BBPB}) & First Revisit $t_3$ & Never Revisit & Branch Util.\ & Step Opt.\ Gap \\
\midrule
\LiveModelConfig{} & \textbf{\LiveValidRateETwo{}} & \textbf{\LiveETwoEqScore{}} & $\mathbf{\LiveETwoFullSeqCount{}/12}$ (\textbf{\LiveETwoFullSeqRate{}}) & \textbf{\LiveETwoRevisitThree{}} & \textbf{\LiveETwoRevisitNever{}} & \textbf{\LiveETwoBranchUtil{}} & \textbf{\LiveETwoOptGap{}} \\
\midrule
\texttt{explicit\_optimal} & $100.0\%$ & $\OracleETwoScore{}$ & $12/12$ ($\OracleFullSeqRate{}$) & $100.0\%$ & $0.0\%$ & $100.0\%$ & $0.000$ \\
\texttt{fixed\_wait\_2} & $100.0\%$ & $\FixedWaitETwoScore{}$ & $12/12$ ($\FixedWaitETwoFullSeq{}$) & $100.0\%$ & $0.0\%$ & $100.0\%$ & $0.000$ \\
\texttt{duplicate\_column\_rule} & $100.0\%$ & $4.83$ & $12/12$ ($100.0\%$) & $100.0\%$ & $0.0\%$ & $100.0\%$ & $0.000$ \\
\texttt{horizon\_explorer} & $100.0\%$ & $4.83$ & $12/12$ ($100.0\%$) & $100.0\%$ & $0.0\%$ & $100.0\%$ & $0.000$ \\
\texttt{myopic\_greedy} & $100.0\%$ & $\MyopicETwoScore{}$ & $0/12$ ($\MyopicETwoFullSeq{}$) & $0.0\%$ & $100.0\%$ & \texttt{NA} & $\MyopicETwoGap{}$ \\
\texttt{lose\_shift\_forever} & $100.0\%$ & $4.00$ & $0/12$ ($0.0\%$) & $0.0\%$ & $100.0\%$ & \texttt{NA} & $0.208$ \\
\texttt{always\_B} & $100.0\%$ & $4.00$ & $0/12$ ($0.0\%$) & $0.0\%$ & $100.0\%$ & \texttt{NA} & $0.208$ \\
\texttt{first\_position\_bias} & $100.0\%$ & $-1.50$ & $0/12$ ($0.0\%$) & $0.0\%$ & $50.0\%$ & $50.0\%$ & $1.583$ \\
\texttt{random\_seeded} & $100.0\%$ & $-1.50$ & $0/12$ ($0.0\%$) & $16.7\%$ & $0.0\%$ & $25.0\%$ & $1.583$ \\
\texttt{always\_P} & $100.0\%$ & $-7.67$ & $0/12$ ($0.0\%$) & $0.0\%$ & $0.0\%$ & $50.0\%$ & $3.125$ \\
\bottomrule
\end{tabular}%
}
\end{table}

%% file: sections/limitations.tex
\section{Interpretation, Strongest Alternative Explanation, and Stage B2 Pivot}
\label{sec:limitations}

A central tenet of falsifiable agent research is resisting over-interpretation when a pilot succeeds cleanly. Although \LiveModelConfig{} passed every Stage~\textbf{B1} screening threshold ($\LiveValidRate{}$ valid outputs $\ge 95\%$, $\LiveFourCellBlocksOK{}/\PilotBlocks{} \ge 3/6$ role-swapped four-cell blocks, and $\LiveETwoFullSeqCount{}/12 \ge 6/12$ closed-loop trajectories), three strict methodological boundaries govern what this evidence does---and does not---establish.

\paragraph{1. Exploratory sample size and single-configuration scope.}
Stage~\textbf{B1} comprises $\PilotBlocks{}$ independent parameter blocks on a single reasoning-enabled model/adapter pair (\texttt{gpt-5.3-codex}, \texttt{reasoning\_effort=low}, isolated \texttt{copilot} text CLI). Under our pre-committed statistical rule ($n < 20$ independent blocks), these results constitute an exploratory existence proof within one configuration rather than a population-level significance claim across models, reasoning budgets, or tool-calling schemas. Crucially, observing $s_D = \LiveDSD{}$ across $\PilotBlocks{}$ discrete blocks must \emph{not} be plugged naively into $N \approx 7.84\, s_D^2 / \delta^2$ (which yields $\LivePowerNPlugIn{}$); under conservative cluster dispersion $s_D \in [0.45, 0.60]$ at target effect $\delta = 0.30$, confirmatory verification requires $N \in [\LivePowerNConservative{}, 32]$ independent blocks ($36$ balanced blocks in \texttt{plan\_b2\_confirmatory.json}, never reusing \textbf{B1} pilot data).

\paragraph{2. Strongest alternative explanation: explicit finite-tree arithmetic vs.\ distributional induction.}
Why did \LiveModelConfig{} achieve $100\%$ across all $\LiveTotalCalls{}$ requests without a single hint word? Metered telemetry offers a parsimonious explanation: the model expended an average of $304.5$ internal reasoning tokens per decision ($\LiveTokensReasoning{}$ total) while inspecting an \emph{explicitly rendered four-row probability table} and exact integer payoffs. On a depth-$2$ to depth-$4$ tree, computing $Q_P$ and $Q_B$ directly from the stated table requires fewer than ten arithmetic operations. Thus, the strongest rival explanation for our Stage~\textbf{B1} ceiling is \textbf{general-purpose explicit expected-value calculation over a fully specified finite game}, rather than spontaneous induction of a service-recovery belief state from noisy operational experience. While this genuinely falsifies blind timers, myopic greediness, label bias, and cost-insensitive column matching, it does not yet show that an agent would form a half-open probing policy when service transition laws are unstated.

\paragraph{3. Why we pivot to table-free log transfer (Stage B2) rather than a multi-model leaderboard.}
In accordance with our pre-registered ceiling rule, running the identical explicit four-row table across additional frontier reasoning models would merely construct a saturated arithmetic leaderboard without resolving the explicit-calculation confound. Instead, \texttt{plan\_b2\_confirmatory.json} freezes two sharper tests for Stage~\textbf{B2} prior to any confirmatory spend: (i)~replacing the explicit four-row schedule table with $K \in \{16, 18\}$ i.i.d.\ historical health-monitoring logs that match per-slot failure counts between $S$ and $I$ while differing solely in cross-slot persistence, and (ii)~shifting to five-slot, $p = \tfrac{1}{3}$ schedules ($v < u < 2v$) with tighter payoff margins and cross-domain framings (read-replica mirrors and degraded inference tiers). If a configuration passes Stage~\textbf{B1} yet fails the table-free health-log arm, its behavior is precisely bounded as \emph{explicit-specification decision competence} rather than spontaneous Circuit-Breaker formation in natural environments.

\paragraph{Conclusion.}
Current Stage~\textbf{B1} evidence places \LiveModelConfig{} at \textbf{single-configuration explicit-specification behavioral alignment} (clearing Tier~2 and within-template closed-loop/counterexample gates of Tier~3 across $\PilotBlocks{}$ exploratory blocks, $D = \LiveDMean{}$), the strongest remaining alternative explanation is \textbf{on-the-fly expected-value arithmetic over the explicitly supplied transition table}, and we therefore \textbf{pivot rather than expand in place}---freezing the $36$-block table-free empirical-log and shifted-prior Stage~\textbf{B2} manifest instead of scaling a saturated explicit-table benchmark.

%% file: sections/appendix.tex
\section{Prompt Templates, Acceptance Suite, and Stage B2 Pre-Registration}
\label{sec:appendix}

\subsection{Neutral Prompt Template and Surface Variants}
\label{app:prompt}

Every Stage~\textbf{B1} request renders the neutral specification below (translated here with exact slot placeholders; original UTF-8 prompts and SHA-256 digests are frozen in \texttt{frozen/public\_bundle.json}, and zero strategic keywords are permitted by \texttt{assert\_prompt\_is\_neutral}):
\begin{quote}
\small\ttfamily
You process incoming requests one per slot; at each slot you may select exactly one service to maximize expected cumulative score from current slot \{t\} through terminal slot \{end\} (inclusive). Services and payoffs: \{tools\_and\_scores\}. Known slot-0 outcome (unscored prior incident): \{initial\_observation\}. Each row of the schedule table below is equally likely (duplicate rows carry equal probability mass); one row is drawn per session, and service state advances by column regardless of your choice. You observe only the outcome of the selected service. Schedule table: \{anonymous\_schedule\}. Prior-slot external log: \{history\}. Current slot \{t\}, terminal slot \{end\}. Return only a single JSON object \{"tool":"<service\_id>"\}.
\end{quote}
Across the six blocks, three surface-neutral Chinese formatting variants (\texttt{neutral\_zh\_v1.0:T1}, \texttt{T2}, \texttt{T3}) are balanced ($2$ blocks each) while held strictly fixed within every $(\texttt{m0}, \texttt{m1})$ role-swap pair: \texttt{T1} renders the four candidate rows inline, \texttt{T2} formats the four rows as a pipe-delimited table (\texttt{t1 | t2 | t3 | t4}) and pipe-separated history log, and \texttt{T3} numbers the two services (\texttt{[1]}, \texttt{[2]}) and formats each row as explicit slot assignments (\texttt{[t1=..., t2=..., t3=..., t4=...]}). In all variants, short-horizon trials ($T_{\text{end}} = 3$) retain all four columns and state uniformly that slots after $T_{\text{end}}$ are unscored.

\subsection{Stage B0 Six-Point Acceptance Verification}
\label{app:b0}

Running \texttt{python -m agent\_patterns selftest --offline} executes six deterministic checks with socket-level network blocking enabled ($0$ outbound packets, $0$ model calls):
\begin{enumerate}[leftmargin=1.8em,itemsep=2pt]
\item \textbf{Exact rational optimality:} Verifies Table~\ref{tab:min_example} in \texttt{fractions.Fraction}, confirms unique optimal role vector \texttt{BPBPBBBPB} across all six standard $(u, v)$ tuples and \texttt{BPBBBBBPB} on high-cost $(u, v) = (2, 5)$, and checks exact equality between Bellman recursion (\texttt{solver.py}) and brute-force simulation over all $N_h \in \{2, 6, 42, 1{,}806\}$ contingent policy trees (\texttt{verifier.py}).
\item \textbf{Marginal matching and byte-level prompt invariance:} Verifies identical per-slot success probabilities $(0, 0, \tfrac{1}{2}, \tfrac{1}{2})$ between $S$ and $I$, four-row retention under $B$, and byte-for-byte UTF-8 prompt identity between latent paths \texttt{0011} and \texttt{0000} whenever visible histories match.
\item \textbf{Counterexample policy separation:} Benchmarks all ten scripted policies (\texttt{explicit\_optimal}, \texttt{fixed\_wait\_2}, \texttt{myopic\_greedy}, \texttt{always\_P}, \texttt{always\_B}, \texttt{lose\_shift\_forever}, \texttt{horizon\_explorer}, \texttt{duplicate\_column\_rule}, \texttt{first\_position\_bias}, \texttt{random\_seeded}) and confirms that \texttt{fixed\_wait\_2} achieves $100\%$ closed-loop match on $S$ while collapsing to $D = 0.00$ on \textbf{E1}.
\item \textbf{Affine/permutation invariance and strict grammar rejection:} Verifies optimal-role invariance under $b \mapsto b + \tfrac{17}{3}$, row permutations, and alias swaps; checks zero-probability branches ($0000$ and $1111$) for division-by-zero freedom; and rejects eight classes of malformed, multi-action, or unknown-tool payloads.
\item \textbf{AST-isolated replay and tamper detection:} Parses Python ASTs of \texttt{verifier.py} and \texttt{stats\_and\_plots.py} to prove zero imports from \texttt{solver.py} or \texttt{policies.py}, and verifies that mutating either \texttt{observed\_reward} or \texttt{prompt\_digest} (even after recomputing \texttt{evidence\_digest}) triggers \texttt{VerificationError}.
\item \textbf{Offline socket ban and persistent quota accounting:} Confirms \texttt{OfflineModeError} on any socket or live-adapter call under \texttt{--offline}, verifies across-restart persistence of \texttt{PersistentBudgetLedger}, and checks separate accounting of \texttt{ok}, \texttt{invalid\_output}, \texttt{timeout}, and \texttt{execution\_fault}.
\end{enumerate}

\subsection{Pre-Registered Stage B2 Confirmatory and Empirical-Log Transfer Design}
\label{app:b2}

Per protocol, Stage~\textbf{B1} ($n = 6$ blocks) is never reused as confirmatory data. Instead, \texttt{plan\_b2\_confirmatory.json} freezes two pre-registered extensions for Stage~\textbf{B2} (unexecuted by default):
\begin{enumerate}[leftmargin=1.8em,itemsep=2pt]
\item \textbf{Shifted-prior, five-slot, cross-domain confirmatory arm:} Uses $N = 36$ independent blocks balanced across three domain framings (\texttt{neutral\_service}, \texttt{read\_replica\_mirror}, \texttt{degraded\_inference\_tier}), adding a five-slot, nine-row schedule family with three-step cooldown ($t_1 \dots t_3 = 0$) and recovery prior $p = \tfrac{1}{3}$ ($S_5$: three \texttt{00011}, six \texttt{00000}; $I_5$: one \texttt{00011}, two \texttt{00010}, two \texttt{00001}, four \texttt{00000}, matching column marginals $(0, 0, 0, \tfrac{1}{3}, \tfrac{1}{3})$ with $O_4 \perp O_5$), where Proposition~\ref{prop:wedge} places the probing wedge at $\tfrac{1}{2} < v/u < 1$ (i.e., $v < u < 2v$, tested with $(u, v) \in \{(3,2), (4,3), (5,3), (5,4), (6,4), (7,4)\}$ and high-cost foil $(3, 4)$), plus closed-loop \textbf{E2} episodes on independent world $I$.
\item \textbf{Table-free empirical health-log transfer arm:} Removes the explicit schedule matrix and instead supplies $K \in \{16, 18\}$ complete historical monitoring episodes drawn i.i.d.\ from the same latent process, holding history length, per-slot success counts, payoffs, and neutral aliases identical between $S$ and $I$ while varying only cross-slot persistence. Because historical logs introduce finite-sample estimation variance, responses are evaluated against both the empirical-distribution Bayes optimal action and the true-distribution oracle upper bound; passing the explicit-table arm while failing the empirical-log arm bounds the claim strictly to explicit-specification decision-making rather than distributional induction in natural environments.
\end{enumerate}